\pdfoutput=1
\documentclass[11pt]{article}
\usepackage[a4paper,margin=25mm]{geometry}
\usepackage[T1]{fontenc}
\usepackage{lmodern}
\usepackage{amsmath,amssymb,amsthm}
\usepackage{booktabs,graphicx}
\usepackage[round,authoryear]{natbib}
\usepackage{microtype}
\usepackage{xcolor}
\usepackage[colorlinks=true,allcolors=blue!45!black]{hyperref}
\hypersetup{
  pdftitle={Observational equivalence and the limits of simulation: risk and confidence sets along parameter fibres},
  pdfauthor={Felipe Ricardo Santos de Gusmão, Pâmella Bezerra Cavalcanti Teixeira, Ânttony Teixeira de Oliveira},
  pdfkeywords={auxiliary measurement; confidence interval; identifiability; minimax risk; simulation study; survival distribution}}

\newtheorem{theorem}{Theorem}
\newtheorem{proposition}[theorem]{Proposition}
\newtheorem{corollary}[theorem]{Corollary}
\theoremstyle{remark}

\newcommand{\E}{\mathbb E}
\newcommand{\Prob}{\mathbb P}
\newcommand{\R}{\mathbb R}
\DeclareMathOperator{\Var}{var}
\DeclareMathOperator{\TV}{TV}
\DeclareMathOperator{\diam}{diam}
\DeclareMathOperator{\sech}{sech}
\DeclareMathOperator{\err}{err}
\newcommand{\Bin}{\operatorname{Bin}}

\title{\bfseries Observational equivalence and the limits of simulation:\\ risk and confidence sets along parameter fibres}
\author{Felipe Ricardo Santos de Gusmão$^{1}$ \and Pâmella Bezerra Cavalcanti Teixeira$^{2}$ \and Ânttony Teixeira de Oliveira$^{1}$}
\date{\small
$^{1}$Instituto de Matemática, Estatística e Física (IMEF), Universidade Federal do Rio Grande (FURG), Rio Grande, RS, Brazil\\
$^{2}$Centro de Ciências Computacionais (C3), Universidade Federal do Rio Grande (FURG), Rio Grande, RS, Brazil}

\begin{document}
\maketitle

\begin{abstract}
\noindent A simulation study records the parameter value that generated each data set, whereas the estimator under study sees only the data. When two parameter values induce the same distribution, the same procedure can therefore show vanishing mean squared error at one value and persistent error at the other. We study how to evaluate procedures on such observational equivalence classes, or fibres, first in the original experiment and then in a design that occasionally measures a coordinate along the fibre. For Gaussian auxiliary measurements and a prespecified pair of parameter values we derive the exact minimax squared risk and the smallest worst-case probability with which a confidence set that covers each target with the nominal probability must contain both. On an unbounded fibre, Bernoulli calibration has infinite minimax risk because it can yield no calibration, whereas a fixed positive number of calibrations with the same expected Fisher information has finite risk; when calibrations are rare but individually precise, the probability of observing none determines both limiting benchmarks. We also quantify near-equivalence close to a stratum where the dimension of the fibre changes. In a reanalysis of 44 published survival times, four starting values for a four-parameter exponentiated generalized Weibull fit return scale estimates from 0.040 to 172.1 at the same maximized likelihood, and the identified exponentiated Weibull fit exceeds the published log likelihood by about 20 units, which reverses the published ranking against the Weibull model. Code reproduces all numerical results.
\end{abstract}

\noindent\textbf{Keywords:} auxiliary measurement; confidence interval; identifiability; minimax risk; simulation study; survival distribution.

\section{Introduction}\label{sec:intro}

Consider simulated exponential observations with rate $\alpha\beta$, and an algorithm that reports the estimated rate as $\widehat\alpha$ and fixes $\widehat\beta=1$. A simulation at $(\alpha,\beta)=(1,1)$ credits this procedure with learning $\alpha$. At $(2,1/2)$ the procedure receives data with exactly the same distribution, yet its limiting squared error for $\alpha$ equals one. For the rate itself the two evaluations agree. The difference arises because a simulation study records the generating parameter as well as the data, whereas the estimator receives only the data; what matters is which part of that additional record enters the performance measure.

The distinction has practical consequences. In a published four-parameter Weibull-type analysis of survival times that we reanalyse in Section~\ref{sec:cases}, equally good fits assign conventional scale values that differ by more than three orders of magnitude, and on the exact equivalence class every positive scale is attained. Two questions follow. What error or uncertainty must any procedure incur across such values? And how much additional measurement would allow a procedure to distinguish them? The first question concerns the observation law; the second concerns the design of the experiment.

Identification as constancy on observational equivalence classes is classical \citep{rothenberg,paulino,basse}, and so is its necessity for consistency \citep{sanmartin}. Parameter redundancy in generated families of distributions is usually detected through rank conditions on derivatives \citep{catchpole,cole}, which require additional hypotheses. When a target is not point identified, the econometric literature on partial identification studies the identified set and confidence sets that cover each of its points \citep{manski,imbens,stoye}, and Bayesian analyses of nonidentified models describe what the prior contributes along the unidentified direction \citep{gustafson}. Lower bounds from pairs of hypotheses go back to Le Cam's two-point method \citep{lecam} and to the modulus of continuity of \citet{donoho}; see also \citet[Chapter~2]{tsybakov}. In biostatistics, sparse auxiliary measurements are familiar as internal validation or calibration substudies in measurement-error problems \citep{carroll}.

We use these foundations to choose pairs of data-generating mechanisms on which a specified target is evaluated, and we add the following. (i) For a design that breaks an equivalence class through occasional Gaussian measurements of a fibre coordinate, Theorem~\ref{th:pair} gives two exact benchmarks from the same likelihood ratio: the minimax squared error of a point report and the smallest probability with which a confidence set with pointwise coverage must contain both targets. The second is an instance of set-valued classification with classwise error control \citep{sadinle}; the first uses the minimum mean squared error for a binary signal in Gaussian noise \citep{guo}. We show how both depend on the distribution of the number of calibrations, including a boundary randomization at an empty calibration sample, and obtain their joint limits (Corollary~\ref{c:limit}). (ii) On an unrestricted fibre, Theorem~\ref{th:whole} shows that the expected Fisher information does not determine minimax risk: a Bernoulli calibration design and a fixed-count design with the same expected information have infinite and finite minimax risk, respectively. This is a design counterpart of the conditionality argument of \citet{cox}. (iii) Proposition~\ref{p:stratum} quantifies near-equivalence along a path that approaches a stratum where the fibre changes dimension. (iv) Sections~\ref{sec:cases} and~\ref{sec:mc} apply the comparison to three published analyses of generated lifetime distributions and give a paired simulation with an analytic benchmark.

Section~\ref{sec:exact} sets out the evaluation of a procedure on an equivalence class, and Section~\ref{sec:geometry} records how information and curvature behave on a smooth quotient. Sections~\ref{sec:cal} and~\ref{sec:weak} contain the calibration design and the singular stratum. Section~\ref{sec:disc} discusses limitations, and the Appendix gives computational details.

\section{Benchmarks on an equivalence class}\label{sec:exact}

Let $\Pi:\Theta\to\mathcal P(\mathcal X)$, $\theta\mapsto P_\theta$, assign a probability measure on a common measurable space to each parameter value. Write $\theta\sim\eta$ when $P_\theta=P_\eta$, and call the equivalence class $[\theta]=\{\eta:\eta\sim\theta\}$ the fibre of $\theta$.

\begin{proposition}[Quotient criterion; \citealp{paulino,basse}]
Let $\pi(\theta)=[\theta]$. For a target $q:\Theta\to\mathcal Q$ the following are equivalent: (a) $q$ is constant on every fibre; (b) there is a unique $\bar q$ on $\Theta/{\sim}$ with $q=\bar q\circ\pi$; (c) there is a unique $q^\ast$ on $\Pi(\Theta)$ with $q=q^\ast\circ\Pi$.
\end{proposition}
\begin{proof}
Under (a) the definitions $\bar q([\theta])=q(\theta)$ and $q^\ast(P_\theta)=q(\theta)$ do not depend on the representative, and uniqueness follows because $\pi$ and $\Pi$ are surjective onto their images. Conversely, either composition takes equal values at equivalent points.
\end{proof}

The criterion is set theoretic. Consistent, regular or efficient estimation requires further assumptions, and a target that varies along a fibre still has the identified set $\{q(\eta):\eta\sim\theta\}$.

For $n\ge1$ independent observations, two product laws coincide if and only if the one-observation laws coincide, as is seen by taking a marginal. Every data-dependent procedure, including a randomized algorithm whose auxiliary randomization does not depend on the parameter, therefore has the same output distribution at equivalent parameter values. Consequently, no estimator taking values in a metric space can converge in probability to two distinct target values along the same sequence of laws, since disjoint neighbourhoods of the two targets would each receive probability tending to one; likewise the rejection probability of any test is the same at equivalent points. Increasing $n$, repeating a simulation and changing the measurement mechanism are thus three different operations, and only the last can separate equivalent parameter values.

For example, the labels of a finite mixture may be permuted without changing the mixing measure. Ordering the atoms selects a canonical representative when the mixing measure is identified and its atoms with positive weight are distinct and orderable. If two atoms coincide, their weights can be split even with ordered locations. For a mixture of Bernoulli laws even distinct, ordered component probabilities remain ambiguous: with equal weights, the pairs $(0.1,0.9)$ and $(0.3,0.7)$ both give the Bernoulli law with mean $0.5$. Conditions on the component family determine whether permutations exhaust the fibre \citep{teicher}.

Hereafter fix a real target taking the values $q_-<q_+$ at two parameter values, with midpoint $m=(q_-+q_+)/2$ and half-gap $d=(q_+-q_-)/2$. For a report $T$ write $R_j(T)=\E_j(T-q_j)^2$, $j\in\{-,+\}$. A confidence set $C$ has pointwise coverage $1-\gamma$ if $\Prob_j(q_j\in C)\ge1-\gamma$ for $j=-,+$, where $0<\gamma<1/2$; randomization independent of the parameter is allowed throughout.

\begin{proposition}\label{p:pair}
(i) If both parameter values induce the same law $P$ of the data, every square-integrable report satisfies
\[
 \tfrac12\{R_-(T)+R_+(T)\}=\E_P(T-m)^2+d^2 .
\]
Hence the minimax squared risk on the pair is $d^2$, attained by $T=m$, and the smallest attainable probability that a confidence set with pointwise coverage $1-\gamma$ contains both targets, and so has diameter at least $2d$, is $1-2\gamma$.

(ii) If the two laws $P_-$ and $P_+$ differ, let $p_\pm$ be their densities with respect to $\mu=P_-+P_+$, with total variation distance $v=\sup_A|P_-(A)-P_+(A)|$ and Hellinger affinity $H=\int(p_-p_+)^{1/2}\,d\mu$. Then every report satisfies
\[
 \max_jR_j(T)\ \ge\ d^2\!\int\frac{2p_-p_+}{p_-+p_+}\,d\mu\ \ge\ d^2\max\{1-v,\;H^2\},
\]
and every confidence set with pointwise coverage $1-\gamma$ contains both targets with probability at least $(1-2\gamma-v)_+$ under either law.
\end{proposition}
\begin{proof}
(i) Expand the squares under $P$; the cross terms cancel. By the union bound, $\Prob(q_-\in C,\,q_+\in C)\ge1-2\gamma$. The bound is attained by reporting $\{q_-\}$ and $\{q_+\}$ each with probability $\gamma$ and $[q_-,q_+]$ otherwise.
(ii) The maximum risk is at least the Bayes risk for equal prior weights, $\frac12\int\{(T-q_-)^2p_-+(T-q_+)^2p_+\}\,d\mu$. Pointwise, $\alpha(t-q_-)^2+\beta(t-q_+)^2\ge4d^2\alpha\beta/(\alpha+\beta)$ for $\alpha,\beta\ge0$ not both zero, which gives the first inequality. Since $2\alpha\beta/(\alpha+\beta)\ge\min(\alpha,\beta)$, the integral is at least $\int\min(p_-,p_+)\,d\mu=1-v$. Since $p_-+p_+=1$ $\mu$-almost everywhere, Cauchy--Schwarz gives $H=\int\{2p_-p_+/(p_-+p_+)\}^{1/2}\{(p_-+p_+)/2\}^{1/2}\,d\mu\le\{\int2p_-p_+/(p_-+p_+)\,d\mu\}^{1/2}$. For coverage, $\Prob_-(q_+\in C)\ge\Prob_+(q_+\in C)-v\ge1-\gamma-v$, and the union bound under $P_-$ gives the claim; the argument under $P_+$ is symmetric. External randomization can be included in the experiment without changing $v$ or $H$.
\end{proof}

The identity in (i) also holds for the two empirical mean losses when each simulated replicate scores the same output $T_r$ against both labels. Thus a single batch of outputs evaluates every representative of an exact fibre. If the target values attained on the fibre have finite infimum $l$ and supremum $u$, the supremum of the quadratic risk over the fibre is $\max\{R(l),R(u)\}$, because $q\mapsto\E_P(T-q)^2$ is a convex quadratic. Applying this to a fitted model requires stating the admissible parameter range: restricting a previously unbounded scale to a numerical box changes the question being asked.

\section{Information on a smooth quotient}\label{sec:geometry}

Suppose there is an exact reduction $\delta:\Theta\to\Psi$, meaning that $\delta(\theta)=\delta(\eta)$ exactly when $P_\theta=P_\eta$. Then $[\theta]\mapsto\delta(\theta)$ is a bijection onto $\delta(\Theta)$, so the reduced coordinates index an identified model. Smooth coordinates carry further information that the set-theoretic bijection does not.

\begin{proposition}[Tangent space and information]\label{p:fisher}
Let $\Theta$ and $\Psi$ be open Euclidean sets, let $\delta$ be continuously differentiable with Jacobian $\dot\delta_\theta$, and let $f_\theta(x)=g_{\delta(\theta)}(x)$ for positive densities on a fixed support. Suppose that the reduced log density is differentiable with square-integrable score $U_\psi$ and positive definite per-observation information $I_\psi=\E_\psi U_\psi U_\psi^\top$. Then
\[
 I_\theta=\dot\delta_\theta^\top I_{\delta(\theta)}\,\dot\delta_\theta,\qquad \ker I_\theta=\ker\dot\delta_\theta .
\]
If $\dot\delta$ has constant rank near $\theta$, the fibre $[\theta]$ is, near $\theta$, an embedded submanifold whose tangent space at $\theta$ is $\ker I_\theta$. If, in addition, $\delta$ and the log likelihood are twice differentiable, the observed information (negative Hessian of the log likelihood) satisfies
\[
 J_\theta=\dot\delta_\theta^\top J_{\delta(\theta)}\,\dot\delta_\theta-\sum_j U^{(n)}_{j}\,\nabla^2\delta_j(\theta),
\]
where $U^{(n)}$ is the sample score in the reduced coordinates. At a stationary point of the reduced likelihood with $J_{\delta(\theta)}$ positive definite, $\ker J_\theta=\ker\dot\delta_\theta$.
\end{proposition}
\begin{proof}
The chain rule gives $U_\theta=\dot\delta_\theta^\top U_{\delta(\theta)}$ on the common support, and taking expectations of outer products gives the information identity. Since $z^\top I_\theta z=\|I_\psi^{1/2}\dot\delta_\theta z\|^2$, its null space is $\ker\dot\delta_\theta$. By the constant-rank theorem, in suitable local coordinates $\delta$ is a projection onto its first $\operatorname{rank}\dot\delta_\theta$ arguments followed by an inclusion, so the level set through $\theta$ varies exactly in the remaining directions; returning to the original coordinates gives the tangent assertion. Differentiating the sample score once more gives the second-order chain rule, and the final assertion follows from the same quadratic-form argument once the sum vanishes.
\end{proof}

The proposition separates failures of a derivative test from failures of identification \citep{rothenberg,cole}. For $X\sim N(t^3,1)$ the parametrization is injective, so every fibre is a single point, yet the information vanishes at $t=0$. For $X\sim N(t^2,1)$ the values $t$ and $-t$ give the same law; each point is isolated in its own fibre, which is what we mean by local identification, but no neighbourhood of $t=0$ is mapped injectively. The second-order term is equally concrete. For one exponential observation $x=2$ with rate $a\beta$, at $a=\beta=1$ the Hessian of the log likelihood has diagonal entries $-1$ and off-diagonal entries $-2$, so its determinant is $-3$, although the expected information has rank one. Away from a stationary point, an invertible numerical Hessian is therefore compatible with structural nonidentification; Section~\ref{sec:cases} shows that this matters in practice.

\paragraph{Invariant targets.}
Suppose the reduced experiment is differentiable in quadratic mean at an interior point $\psi$ with nonsingular information, and $\widehat\psi$ is regular and efficient there. For a differentiable scalar functional $\varphi$ the efficient influence function is $\nabla\varphi(\psi)^\top I_\psi^{-1}U_\psi(X)$, and
\[
 \sqrt n\{\varphi(\widehat\psi)-\varphi(\psi)\}\ \rightsquigarrow\ N\{0,\nabla\varphi(\psi)^\top I_\psi^{-1}\nabla\varphi(\psi)\},
\]
because this function lies in the span of the score and its covariance with the score is $\nabla\varphi(\psi)$ \citep[Chapter~8]{vdv}. For an asymptotically normal estimator with covariance $V$ the same delta method applies with $V$, without an efficiency claim. The asymptotic variance does not depend on which smooth reduced coordinates are used. This covers a fixed interior quantile and the survival probability or hazard at a fixed time, whenever the respective function is differentiable; at a point where $\nabla\varphi=0$ the first-order variance vanishes and a higher-order analysis is needed.

\section{An experiment that separates the representatives}\label{sec:cal}

Suppose that two representatives induce the same law of the primary data. Independently for each of $n$ units, a calibration flag is recorded with probability $\rho$. A flagged unit yields one additional Gaussian measurement of a coordinate along the fibre, with known variance $\sigma^2$ and mean $u_-$ or $u_+>u_-$ under the two representatives; flags, Gaussian errors and primary observations are mutually independent. Let $h=(u_+-u_-)/(2\sigma)$ and centre and scale each measurement so that $Y_j\sim N(\pm h,1)$. The measured coordinate need not be the scientific target $q$: calibrating a log scale may be feasible, for instance, even when a shape coefficient cannot be measured directly. The results of this section concern the stated design and the two known alternatives, so they are lower bounds for any larger model containing them.

Let $K\sim\Bin(n,\rho)$ be the number of calibrations, and let $W=h\sum_{j=1}^K Y_j$, with $W=0$ when $K=0$. The likelihood ratio of the plus to the minus alternative is $\exp(2W)$, so $W$ is sufficient for the pair. Given $K=k$ and the plus alternative, $W\sim N(t,t)$ with $t=kh^2$. Expectations with subscript $M$ refer to the equal mixture of the two joint laws. With equal prior weights the posterior probability of the less likely alternative is
\[
 \err(w)=\{1+\exp(2|w|)\}^{-1}.
\]

\begin{theorem}[Two-point risk and interval frontier]\label{th:pair}
For every $h>0$, $0\le\rho\le1$ and $0<\gamma<1/2$:
\begin{enumerate}\renewcommand{\labelenumi}{(\roman{enumi})}
\item The minimax squared risk for the target $q$ is $d^2\,\E\,g(Kh^2)$, where
\[
 g(t)=e^{-t/2}\,\E\{\sech(\sqrt t\,Z)\},\qquad Z\sim N(0,1),\qquad g(0)=1,
\]
and it is attained by the report $m+d\tanh W$.
\item Let $\phi^\ast$ maximize $\E_M\phi(W)$ over measurable $\phi:\R\to[0,1]$ subject to $\E_M\{\err(W)\phi(W)\}\le\gamma$. Over all confidence sets with pointwise coverage $1-\gamma$,
\[
 \inf_C\max_{j}\Prob_j\{\diam(C)\ge2d\}=\inf_C\max_{j}\frac{\E_j\diam(C)}{2d}=1-\E_M\phi^\ast(W).
\]
A maximizer $\phi^\ast$ selects values of $W$ in decreasing order of $|W|$ and randomizes at the boundary if necessary. Both infima are attained by the set that, with probability $\phi^\ast(W)$, is the singleton at the more probable target (ties broken by a fair coin) and is $[q_-,q_+]$ otherwise.
\end{enumerate}
\end{theorem}
\begin{proof}
(i) Write $q=m+dB$ with $B\in\{-1,1\}$ and give $B$ equal prior weights. The posterior mean of $B$ is $\tanh W$ and its posterior variance is $\sech^2W$. The reflection $Y\mapsto-Y$ exchanges the two laws and maps $\tanh W$ to $-\tanh W$, so the posterior-mean report has equal risk at both points; its maximum risk therefore equals its Bayes risk, which bounds the maximum risk of every report from below. For $t>0$ the mixture density of $W$ relative to the $N(0,t)$ density is $e^{-t/2}\cosh w$, so $\E_M(\sech^2W\mid K=k)=e^{-t/2}\E\{\sech(\sqrt t Z)\}=g(t)$. The case $t=0$ is immediate.

(ii) First replace any $C$ by $[q_-,q_+]$ if it contains both targets, by the singleton at the target it contains if it contains exactly one, and by an arbitrary singleton otherwise. This weakly increases coverage at both points and weakly decreases both criteria, and the new set has diameter $0$ or $2d$. Next, let $C^{\rm R}$ be the reflected rule, which applies $C$ to the reflected data and reflects the result. Using $C$ or $C^{\rm R}$ with probability $1/2$ each averages the two noncoverage probabilities and the two full-span probabilities, so it increases neither maximum; hence we may restrict attention to symmetric rules, for which each criterion takes the same value under both alternatives and under $M$. For a symmetric rule, first replace any singleton by the singleton at the more probable target given the data (a fair coin on ties); this keeps the rule symmetric, leaves the full-span probability unchanged and does not increase noncoverage. Then let $\phi$ be the conditional probability of reporting a singleton given the data. The full-span probability is $1-\E_M\phi$ and the noncoverage is $\E_M\{\phi\,\err(W)\}$; since $\err$ depends on the data only through $W$, replacing $\phi$ by $\E_M(\phi\mid W)$ changes neither quantity. This leaves the stated linear programme. If $\E_M\err(W)\le\gamma$, then $\phi^\ast\equiv1$. Otherwise let $\phi_c$ select $\{\err(W)<c\}$, with randomization on $\{\err(W)=c\}$ chosen so that the constraint holds with equality. For every feasible $\phi$, $(c-\err)(\phi_c-\phi)\ge0$ pointwise, so $c\,\E_M(\phi_c-\phi)\ge\E_M\{\err(\phi_c-\phi)\}\ge0$, which proves optimality, including at the atom $W=0$ produced by $K=0$. Because $\err$ decreases in $|w|$, $\{\err(W)<c\}=\{|W|>c'\}$ for some $c'$. The attaining rule is symmetric and has diameter $0$ or $2d$, which gives both equalities.
\end{proof}

\paragraph{Computation.} Write $w_k=\Prob(K=k)$, $t_k=kh^2$ and let $\Phi$ be the standard normal distribution function. For a cutoff $c\ge0$, the probabilities under the plus alternative that a positive count yields a wrong or a correct singleton are
\[
 p_{\rm w}(c)=\sum_{k\ge1}w_k\,\Phi\{(-c-t_k)/\sqrt{t_k}\},\qquad
 p_{\rm c}(c)=\sum_{k\ge1}w_k\,\Phi\{(t_k-c)/\sqrt{t_k}\}.
\]
If $p_{\rm w}(0)>\gamma$, solve $p_{\rm w}(c)=\gamma$; the minimum full-span probability is $1-p_{\rm w}(c)-p_{\rm c}(c)$. Otherwise every positive count yields a singleton, and fair singletons are released from the event $K=0$ up to the remaining budget, so that the minimum full-span probability is $[w_0-2\{\gamma-p_{\rm w}(0)\}]_+$. This boundary randomization matters when each calibration is highly informative, and calculations based only on a continuous cutoff miss it. The minimax risk is computed by one-dimensional quadrature of $g$ and binomial summation.

\begin{corollary}[Rare and precise calibration]\label{c:limit}
(i) If $n\rho_n\to\tau\in[0,\infty)$ and $h_n\to\infty$, the minimax squared risk divided by $d^2$ tends to $e^{-\tau}$ and the minimum full-span probability tends to $(e^{-\tau}-2\gamma)_+$.
(ii) For any triangular array of designs with $h_n>0$, let $H_n=(1-\rho_n+\rho_ne^{-h_n^2/2})^n$ be the Hellinger affinity of the two joint laws. The minimax squared risk $r_n$ satisfies
\[
 H_n^2\ \le\ r_n/d^2\ \le\ H_n ,
\]
so $r_n/d^2\to0$ if and only if $-n\log(1-\rho_n+\rho_ne^{-h_n^2/2})\to\infty$.
\end{corollary}
\begin{proof}
(i) On $\{K=0\}$ the posterior variance of $B$ is one. On $\{K=k>0\}$, $g(kh_n^2)\le e^{-h_n^2/2}$ because $\sech\le1$, and the probability of a wrong singleton at cutoff zero is $\Phi(-h_n\sqrt k)\le\Phi(-h_n)$. Hence $p_{\rm w}(0)\to0$ while $w_0=(1-\rho_n)^n\to e^{-\tau}$, and the computation above gives both limits.
(ii) The affinity $\int(pq)^{1/2}$ of one unit is $1-\rho_n+\rho_n e^{-h_n^2/2}$, since that of $N(h,1)$ and $N(-h,1)$ is $e^{-h^2/2}$, and independence gives the $n$th power. The upper bound follows from $g(t)\le e^{-t/2}$, because $\E e^{-Kh^2/2}=H_n$. The lower bound is Proposition~\ref{p:pair}(ii) applied to the two joint laws. Both bounds tend to zero exactly when $H_n\to0$.
\end{proof}

\begin{figure}[tb]
\centering\includegraphics[width=.94\linewidth]{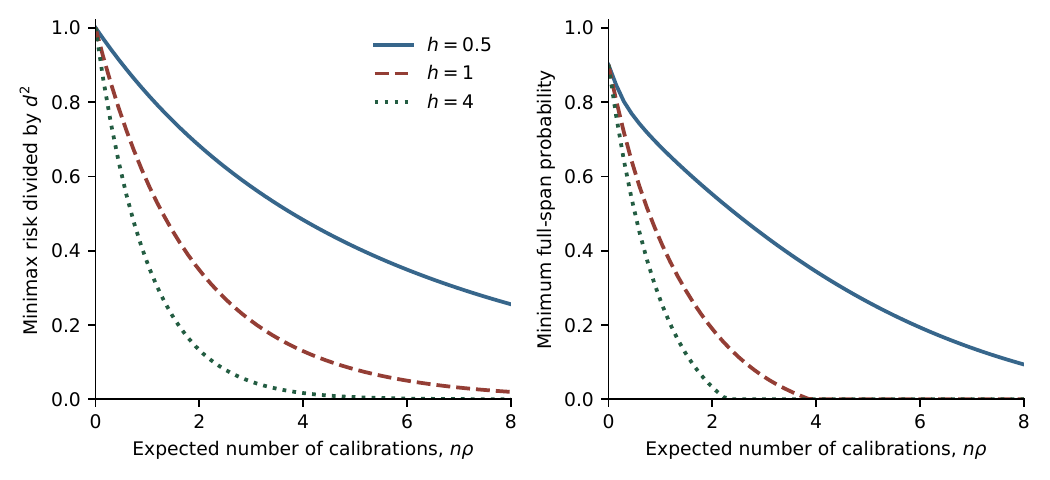}
\caption{Benchmarks for a pair whose calibration means are $2h$ standard deviations apart, with $n=100$ units. Left: minimax squared risk divided by $d^2$. Right: smallest probability that a confidence set with 95\% pointwise coverage contains both targets. The full-span probability can reach zero, so that a singleton attains nominal coverage, while the squared risk remains positive.}\label{fig:frontier}
\end{figure}

Figure~\ref{fig:frontier} contrasts set-valued and point decisions. With $n=100$, $\rho=0.01$ and $h=1$, the normalized risk is $0.584$ and the minimum full-span probability is $0.426$. Raising $h$ to $4$ with the same expected number of calibrations reduces these to $0.366$ and $0.266$; the probability of no calibration is $0.366$ in both designs, so with precise calibrations almost all remaining uncertainty comes from the event $K=0$. With ten expected calibrations and $h=1$, a singleton already attains 95\% coverage of the two-point parameter. These are oracle benchmarks for a prespecified pair; singletons do not provide a confidence procedure for an unrestricted continuous parameter.

\subsection{A design consequence on a whole fibre}
Now let the calibration mean $u$ range over $\R$ along a single fibre of the primary law, and let the target be $u$ itself. Let the number of calibrations $K$ be any nonnegative integer random variable whose distribution does not depend on $u$ and which is observed by the analyst; conditionally on $K$ the calibration measurements are independent $N(u,\sigma^2)$. The primary data are independent of the calibrations and carry no information about $u$ along this fibre.

\begin{theorem}[Uniform risk and the number of calibrations]\label{th:whole}
On the unrestricted fibre the minimax quadratic risk for $u$ equals $\sigma^2\E(1/K)$, with the convention $1/0=+\infty$. If $\Prob(K=0)>0$ and $u$ is instead restricted to an interval of length $L$, the minimax risk $r_L$ satisfies
\[
 \Prob(K=0)\,L^2/4\ \le\ r_L\ \le\ \Prob(K=0)\,L^2/4+\sigma^2\E(K^{-1};K>0),
\]
where $\E(K^{-1};K>0)=\sum_{k\ge1}\Prob(K=k)/k$. In particular $r_L/L^2\to\Prob(K=0)/4$ as $L\to\infty$.
\end{theorem}
\begin{proof}
Under a $N(0,\nu^2)$ prior for $u$ the posterior variance is $(\nu^{-2}+K/\sigma^2)^{-1}$, also when $K=0$, and its expectation bounds the maximum risk of every rule from below. Letting $\nu\to\infty$, monotone convergence gives the lower bound $\sigma^2\E(1/K)$. If $\Prob(K=0)=0$, the mean of the calibration measurements has risk $\sigma^2\E(1/K)$ for every $u$. On an interval, the maximum risk is at least the average risk at the two endpoints, and on $\{K=0\}$ both endpoints induce the same law of the data; Proposition~\ref{p:pair}(i), applied conditionally on $K=0$, gives the lower bound after discarding the nonnegative contribution of positive counts. For the upper bound, report the midpoint when $K=0$ and otherwise the calibration mean projected onto the interval, whose error is no larger than that of the unprojected mean.
\end{proof}

Suppose that $n\rho=\mu$ is a positive integer and $\rho<1$. Bernoulli calibration and a design with exactly $\mu$ calibrations have the same expected Fisher information $\mu/\sigma^2$ for $u$, and both identify $u$. For fixed $n$, however, the first has infinite minimax risk on the line and the second has risk $\sigma^2/\mu$. There is no contradiction with pointwise consistency as $n\rho\to\infty$: the supremum over an unbounded fibre is taken before the sample size increases. A design that guarantees even one measurement removes the infinite-risk obstruction, and when the count is always positive Jensen's inequality gives $\E(1/K)\ge1/\E K$, so a fixed count is optimal among count designs with the same mean. The point is the one made by \citet{cox} for a random choice of measuring instrument: an unconditional average of information can be a poor summary of what a given experiment can deliver.

\section{Pairs approaching an exceptional stratum}\label{sec:weak}

Sparse calibration departs from exact equivalence by changing the design. A model can also depart from it with the design held fixed. Consider the exponentiated generalized Kumaraswamy family \citep{elgarhy}, which after one reduction has distribution function
\[
 F_{a,b,r}(x)=\{1-(1-x^a)^r\}^b,\qquad 0<x<1,\quad a,b,r>0;
\]
in the original four-coefficient construction, $r$ is itself a product of two positive coefficients. A second collapse occurs at $r=1$, where the law is $F(x)=x^{ab}$ and depends on $(a,b)$ only through $ab$. Away from this stratum the three coordinates are identified: the survival function satisfies $1-F(x)\sim b\{a(1-x)\}^r$ as $x\to1$, which determines $r$, and $F(x)\sim r^bx^{ab}$ as $x\to0$, which determines $ab$ and $r^b$, hence $b$ and $a$ when $r\ne1$. Thus the reduced three-dimensional parameter has singleton fibres for $r\ne1$ and one-dimensional fibres at $r=1$. This change of dimension lies outside the constant-rank part of Proposition~\ref{p:fisher}.

To construct near-equivalent pairs, fix $m_0=ab>0$ and two distinct values $a_0,a_1$, and let $P_{j,\epsilon}$ be the law with parameters $(a_j,m_0/a_j,1+\epsilon)$. With $v=x^a$, the score for $r$ at $r=1$ is
\[
 U_a(x)=1+\log(1-v)-(m_0/a-1)(1-v)\log(1-v)/v .
\]
\begin{proposition}\label{p:stratum}
Let $\omega^2=\int_0^1\{U_{a_0}(x)-U_{a_1}(x)\}^2\,m_0x^{m_0-1}\,dx$. Then $0<\omega^2<\infty$, and the one-observation Hellinger affinity of $P_{0,\epsilon}$ and $P_{1,\epsilon}$ satisfies
\[
 H_1(\epsilon)=1-\omega^2\epsilon^2/8+o(\epsilon^2)\qquad(\epsilon\to0).
\]
Consequently, if $\epsilon_n\to0$, the $n$-observation affinity $H_1(\epsilon_n)^n$ tends to $1$, to $\exp(-\omega^2z^2/8)$ or to $0$ according as $n\epsilon_n^2$ tends to $0$, to $z^2\in(0,\infty)$ or to $\infty$.
\end{proposition}
\begin{proof}
The density is $abr\,x^{a-1}(1-x^a)^{r-1}\{1-(1-x^a)^r\}^{b-1}$, and differentiating its logarithm with respect to $r$ at $r=1$ gives $U_a$. For fixed $(a,b)$ and $3/4\le r\le5/4$, the squared derivative in $r$ of the square-root density is bounded near $x=0$ by a constant multiple of $x^{ab-1}$, since the term in braces is comparable to $x^a$ and the score is bounded there; near $x=1$ it is bounded by a constant multiple of $(1-x)^{-1/4}\{1+\log^2(1-x)\}$; and it is bounded on compact subintervals of $(0,1)$. Dominated convergence therefore gives the $L^2$ derivative $U_a(x)\{m_0x^{m_0-1}\}^{1/2}/2$ at $r=1$, where both laws equal the law with density $m_0x^{m_0-1}$. Subtracting the two expansions and using $1-H_1=\frac12\int(p^{1/2}-q^{1/2})^2$ gives the expansion. Finally $U_a(x)\to m_0/a$ as $x\to0$, so the two scores differ on an interval and $\omega^2>0$; the limits follow on raising $H_1(\epsilon_n)$ to the $n$th power.
\end{proof}

For $m_0=2$, $a_0=1$ and $a_1=2$, numerical integration gives $\omega^2=0.1503034$. With $\epsilon_n=n^{-1/2}$, direct integration of the squared difference of square-root densities gives $n$-observation affinities $0.98294$, $0.98191$ and $0.98155$ for $n=50$, $500$ and $5000$, against the limit $\exp(-\omega^2/8)=0.98139$. Proposition~\ref{p:pair}(ii) bounds the maximum risk divided by $d^2$ below by $H_n^2$, which tends to $\exp(-\omega^2/4)=0.96312$, for any target whose values on the two members of the pair are $2d$ apart; the bound through total variation alone, using $\TV\le(1-H_n^2)^{1/2}$, would give only $0.808$. Although both models are point identified at each finite $n$, along this sequence no test can distinguish the two alternatives with both error probabilities tending to zero. The bound is specific to this path and does not assert a uniform rate near every singular stratum.

\section{Reanalysis of two published lifetime-distribution fits}\label{sec:cases}

\subsection{Four Weibull coefficients and three identified coordinates}

To match the published application below, $\lambda$ denotes a conventional scale, so that the inverse scale $\alpha$ in the form $a(\alpha x)^s$ equals $1/\lambda$. The exponentiated generalized Weibull (EGW) law is
\[
 F(x)=\{1-\exp[-a(x/\lambda)^s]\}^b=(1-e^{-kx^s})^b,\qquad k=a\lambda^{-s},\quad x>0 .
\]
Its generator is that of \citet{cordeiro2013}, and the redundancy of its four coefficients was studied by \citet{gusmao}: the reduced law is the exponentiated Weibull (EW) distribution of \citet{mudholkar}. The reduction is exact. Writing $S=1-F$, we have $S(x)\sim be^{-kx^s}$ as $x\to\infty$, so $s$ is the limit of $\log\{-\log S(x)\}/\log x$, then $k$ is the limit of $-\log S(x)/x^s$, and finally $b$ is the limit of $e^{kx^s}S(x)$. Hence the fibre in $(a,b,\lambda,s)$ through a point with reduced coordinates $(k,s,b)$ is $\{(ku^s,b,u,s):u>0\}$. In the log coordinates $(\log a,\log\lambda,\log s,\log b)$ its tangent direction is $(s,1,0,0)$, the score in this direction vanishes for every sample, and the profile likelihood of $\lambda$ is constant, since every slice $\lambda=\text{const}$ contains the whole reduced family.

\citet[Table~4]{klak} reports a four-coefficient EGW fit, with a separate standard error for each coefficient, as a comparator for 44 survival times of patients with head and neck cancer listed in Section~6.2 of that paper. The list is usually attributed to the trial data of \citet{efron}, which contain censored follow-up; the published list has no censoring indicators. We transcribed the 44 values and used the complete-data likelihood for precisely these times, so the analysis below reproduces a published distributional comparison and is not a censoring-adjusted clinical analysis.

For fixed $(k,s)$ the likelihood is maximized in $b$ at
\[
 \widehat b(k,s)=-n\Big/\sum_{i=1}^n\log\{1-\exp(-kx_i^s)\}.
\]
We maximized the resulting two-variable profile in $(\log(kx_0^s),\log s)$, where $x_0$ is the sample geometric mean, using stable evaluation of $\log(1-e^{-z})$ and nine Nelder--Mead starts, all recorded in the supplementary code. All nine returned convergence code zero and log likelihood $-277.34473$ to five decimals, and an independent three-coordinate quasi-Newton fit agreed to within $10^{-7}$. The largest absolute reduced score at the retained solution was below $5\times10^{-6}$. The estimates were $\widehat k=0.97071$, $\widehat s=0.28613$ and $\widehat b=32.164$. The EW fit improves on the Weibull fit by a likelihood-ratio statistic of $8.99$ on one degree of freedom.

\begin{table}[tb]
\centering
\caption{Fits to the 44 listed survival times. Published values are from \citet[Table~4]{klak}; their log likelihoods, in parentheses, are implied by AIC$\,=2p-2\ell$ with $p$ coefficients. The third row evaluates the rounded published EGW coefficients under the printed EGW density; the remaining rows are maximum likelihood fits to the transcribed values.}\label{tab:aic}
\begin{tabular}{lcrr}
\toprule
Source and model & $p$ & Log likelihood & AIC\\
\midrule
Published Weibull & 2 & $(-281.844)$ & 567.6877\\
Published EGW & 4 & $(-297.180)$ & 602.3591\\
Rounded published EGW coefficients & 4 & $-297.5538$ & 603.1076\\
Refitted Weibull & 2 & $-281.8416$ & 567.6833\\
Refitted EW (identified EGW) & 3 & $-277.3447$ & 560.6895\\
Same EW fit, nominal four-coefficient count & 4 & $-277.3447$ & 562.6895\\
\bottomrule
\end{tabular}
\end{table}

Table~\ref{tab:aic} reverses the published ordering of the Weibull and EGW comparators. The reversal is not caused by the parameter count: counting three identified coordinates instead of four lowers AIC by only two units, and even with the nominal four-coefficient penalty our fit gives $562.6895<567.6877$. It is caused by a log likelihood about 20 units higher than the published one. The rounded published coefficients give a slightly different AIC from the published table, and the original code and unrounded output would be needed to explain the difference; no assumption about the published optimizer is needed to exhibit the higher likelihood. The comparison uses only the attained value $-277.3447$, which bounds the maximized EW and EGW log likelihoods from below; the nine starts and the agreement between algorithms are evidence, not a certificate, that it is the global maximum, and the reversal does not depend on that. The same nesting argument applies to the other comparators in that table. The beta-Weibull and Kumaraswamy--Weibull families contain the EW as the special case in which their second shape parameter equals one \citep{famoye,cordeiro2010}, so their maximized log likelihoods are at least $-277.3447$ and their four-coefficient AIC values are at most $562.6895$, against the published $602.5257$ and $604.0207$. The five-parameter model proposed by \citet{klak} has the EW as a special case (Table~1 of that paper); its published AIC of $565.1112$ implies a log likelihood of $-277.5556$, below that of its own EW submodel, so its correctly maximized AIC is at most $564.6895$. Similarly, the alpha power Weibull comparator of that table, the case $a=b=1$ of equation~(5) of that paper, reduces to the Weibull when its alpha power parameter equals one; its published AIC of $570.2769$ implies a log likelihood of $-282.138$, below that of the refitted Weibull, so its correctly maximized AIC is at most $569.6833$. These bounds do not identify the best model, which would require refitting every comparator, but they show that the published ranking is not determined by maximized likelihoods.

Fitting the four original coefficients directly exposes the mechanism. We maximized the four-coordinate likelihood from $(a,\lambda)=(u,u)$ with $s=b=1$, for $u=0.1,1,10,100$. The fitted values of $\lambda$ were $0.0402$, $0.3053$, $54.8001$ and $172.1156$, all with log likelihood $-277.34473$ to five decimals; their spread reflects only where each run stopped on the ridge. Standard errors for $a$ and $\lambda$ separately cannot be obtained from full-rank likelihood theory in the unrestricted four-coordinate model. At the rounded published coefficients, by contrast, the reduced score is far from zero (its components are $5.1$, $35.6$ and $14.6$ in our coordinates), so the curvature term in Proposition~\ref{p:fisher} does not vanish and the four-coordinate observed information can be nonsingular. In the log coordinates above its eigenvalues are $-0.56$, $0.38$, $10.3$ and $599.6$: the matrix is invertible but indefinite, and the diagonal of its inverse is approximately $(-1.08,1.89,0,0.15)$. The zero is exact: differentiating the identity $t^\top\nabla\ell=0$, with $t=(s,1,0,0)^\top$, gives $J t=s\,(\partial\ell/\partial v_1)\,e_3$ for the observed information $J$ and $v_1=\log a+s\log(x_0/\lambda)$, so $(J^{-1})_{33}=0$ whenever $J$ is invertible. An indefinite inverse cannot serve as a covariance estimate. Standard errors reported for redundant coefficients at a point that is not a maximizer therefore do not come from a valid covariance matrix of this kind, and they carry no information about the scale.

The fitted population median, in contrast, is invariant:
\[
 Q(p)=\{-\log(1-p^{1/b})/k\}^{1/s},\qquad p=1/2 .
\]
Three exactly lifted representatives with $\lambda=0.55475$, $1.10949$ and $2.21899$ give the same median, $123.165$ in the recorded time unit. The eigenvalues of the reduced observed information in our log coordinates were $545.30$, $90.95$ and $0.188$, and the estimated correlations between coordinates exceed $0.97$ in absolute value; within the EW model, $b$ is therefore poorly determined (the standard error of $\log\widehat b$ is $2.17$), although the median is not. The delta-method standard error of $\log\widehat Q(0.5)$ was $0.1697$, giving an approximate model-based 95\% interval of $[88.32,171.76]$. As a check, the profile likelihood interval obtained by substituting $k=-\log(1-0.5^{1/b})/q^s$ for a candidate median $q$, maximizing over $(\log s,\log b)$ from three starting values and using the $\chi^2_1$ cutoff, is $[88.23,172.67]$. Both intervals rely on a regular interior approximation with 44 observations, and their frequentist coverage has not been established here.

Proposition~\ref{p:pair} quantifies what is lost for the scale. At the first and last of the three representatives above, which have the same law and scales differing by a factor of four, any report for $\log\lambda$ has maximum squared risk at least $(\log4)^2/4$, and any confidence set covering each value of $\log\lambda$ with probability $0.95$ contains both, and so has diameter at least $\log 4$ (length, if the set is an interval), with probability at least $0.90$. Over the whole unbounded fibre the risk is infinite. A calibration of $\log\lambda$ would instead place these two representatives in the experiment of Theorem~\ref{th:pair}.

\subsection{A published inverse-Weibull example}
The Kumaraswamy inverse Weibull distribution of \citet{shahbaz} has $F(x)=1-\{1-\exp(-a\alpha x^{-\beta})\}^b$. The transformed function $1-F(1/y)$ is an EW distribution function with $(k,s,b)=(a\alpha,\beta,b)$, so the tail argument of the previous subsection shows that $(a\alpha,\beta,b)$ is an exact reduction. In the survival-time row of their Table~5.1 the rounded estimates are $a=19.95$, $\alpha=0.45$, $b=3195.14$ and $\beta=0.73$, reported with separate standard errors $2.95$ for $a$ and $0.07$ for $\alpha$. Replacing the first two values by $39.90$ and $0.225$ preserves the product $8.9775$, and hence every likelihood contribution. The ordinary Fisher information cannot supply an invertible four-coordinate covariance matrix here. This algebraic reassessment of the published fit requires neither the individual records nor assumptions about how the standard errors were computed.

\section{Designing a paired simulation study}\label{sec:mc}

A simulation study specifies its aims, data-generating mechanisms, estimands, methods and performance measures \citep{morris}. For a question about identification two further elements are useful: an explicit statement of which mechanisms induce the same observable law, and a rule for the method that depends on the data alone. A method initialized at the true parameter value receives an input that differs between equivalent mechanisms, and so evaluates a different experiment from the one in which the truth is withheld.

\paragraph{A check with known risk.}
Return to the introductory example. For primary observations from the exponential law with rate one, report $T=(n-1)/\sum_iX_i$ as $\widehat\alpha$ and fix $\widehat\beta=1$. Inverse moments of the gamma distribution give $\E T=1$ and $\Var(T)=1/(n-2)$ for $n>2$, so the squared risk for $\alpha$ is $1/(n-2)+(1-\alpha)^2$. For each $n$ we generated $20{,}000$ gamma sums and scored each output against both labels $\alpha=1$ and $\alpha=2$. At $n=50$ the two estimated risks were $0.02066$ and $1.02003$, and at $n=5000$ they were $0.000198$ and $0.999981$. The exact difference is one for every $n$; the paired difference of losses is $3-2T$, whose Monte Carlo standard error is $2/\{(n-2)R\}^{1/2}$ for $R$ replicates. The empirical risk for the rate $\alpha\beta$ equals the first of the two risks under either labelling. In this design the sample size controls the variance of the fitted rate, the number of replicates controls the simulation error, and the reporting convention alone fixes the gap between the two risks.

\paragraph{Revisiting a published simulation design.}
\citet{gusmao} generated EGW samples by inversion at $(a,b,\alpha,s)=(2,3,4,5)$, with $\alpha$ an inverse scale and $s$ the shape, and compared maximum likelihood estimates of all four coefficients obtained by quasi-Newton, simulated annealing and Nelder--Mead optimization, in order to illustrate a redundancy that they had established analytically. We pair their generating point with $(64,3,2,5)$, which has the same $k=a\alpha^s=2048$; with common uniform variates the two inverse transforms agree exactly at every draw. The population median is $0.238440$. In 4000 independent samples per size, the mean squared errors of the sample median were $2.89\times10^{-5}$ at $n=50$ and $1.51\times10^{-6}$ at $n=1000$, with Monte Carlo standard errors $6.65\times10^{-7}$ and $3.29\times10^{-8}$, identical under both mechanisms. Scoring the same replicates for the coefficient $a$ instead gives, by Proposition~\ref{p:pair}, an exact lower bound of $31^2$ on the maximum risk of any report. The construction uses the published generating parameters; it does not reconstruct the random seeds or the algorithms of the earlier study.

\paragraph{Recommendations for reporting.}
For a proposed family of distributions we suggest the following. (a) State the observation mechanism and the estimand in scientific units. (b) Exhibit a pair of parameter values that changes the estimand while preserving the law, or prove that the proposed reduction separates all laws on the stated parameter domain. (c) For a scalar estimand on a bounded exact fibre, compare the worst-case squared risk at the extreme values of the estimand; for an approximate fibre, compute an affinity or a justified bound at the actual sample size, as in Proposition~\ref{p:stratum}. (d) Record starting values, constraints and stopping criteria separately from the statistical model, and verify that a reported fit attains at least the maximized likelihood of every nested submodel. (e) Report an identified functional with its uncertainty, together with a loss or coverage benchmark for any disputed coordinate. (f) If an original coordinate is indispensable, specify the additional measurement and how often it is guaranteed to occur.

\section{Discussion}\label{sec:disc}

An equivalence-class calculation informs three stages of an investigation. In a simulation study it determines which changes of the generating value can be evaluated on the same outputs. In an empirical fit it distinguishes an arbitrary coefficient from an estimable survival curve or quantile, and it supplies simple checks, such as the nesting bounds in Section~\ref{sec:cases}, that a reported maximum must pass. At the design stage it identifies a coordinate worth measuring and makes the cost of an empty calibration sample explicit. The conclusions can differ sharply between a fixed pair, a bounded fibre and an unrestricted fibre.

The benchmarks depend on the observation model. The interval frontier of Theorem~\ref{th:pair} uses reflection symmetry, Gaussian noise with known variance, calibration independent of everything else and a known pair. Heteroscedastic or selectively recorded calibration would change the likelihood ratio and could destroy the equal-risk argument, and an unknown calibration variance would require a further nuisance analysis. In observational applications, censoring, covariates and repeated measurements on the same unit also change the experiment; in particular, our survival reanalysis treats the published times as complete. A natural next question is how to allocate a fixed calibration budget when several fibre directions compete. The calculations here supply finite-sample benchmarks against which such designs can be compared.

\section*{Data and code availability}
The 44 survival times are transcribed from \citet[Section~6.2]{klak}. The supplementary files contain the data and two scripts, provided as ancillary files with the arXiv version of this paper. The base R script \texttt{analysis.R} (R~4.5.0, no additional packages) reproduces the fits, the four-coordinate starts, the median intervals, the calibration benchmarks and their Monte Carlo check, the affinities and both simulations. The Python script \texttt{verify.py} independently checks the main deterministic calculations, reports the four-coordinate curvature diagnostics, implied published log likelihoods and nesting bounds of Section~\ref{sec:cases} and the risk bounds of Section~\ref{sec:weak}, and draws Figure~\ref{fig:frontier}.

\appendix
\section{Computational details}\label{app:comp}
The code uses the published times in their printed order and $x_0=\exp(n^{-1}\sum_i\log x_i)$. For $v=(\log(kx_0^s),\log s,\log b)$, $y_i=\log(x_i/x_0)$ and $z_i=\exp(v_1+e^{v_2}y_i)$, the EW log likelihood is
\[
 n(v_1+v_2+v_3-\log x_0)+(e^{v_2}-1)\sum_i y_i-\sum_i z_i+(e^{v_3}-1)\sum_i\log(1-e^{-z_i}).
\]
We evaluate $\log(1-e^{-z})$ as \texttt{log(-expm1(-z))} for $z<\log2$ and as \texttt{log1p(-exp(-z))} otherwise. The nine starting values for the profile in $(v_1,v_2)$ form the grid $\{-2,0,2\}\times\{-1,0,1\}$. The following fragment verifies the tangent direction and the invariance of the median; \texttt{H} is the reduced observed information, \texttt{k}, \texttt{s} and \texttt{b} are reduced estimates, \texttt{lambda} is a chosen positive scale and \texttt{D} is the Jacobian of $v$ with respect to $(\log a,\log\lambda,\log s,\log b)$.
\begin{verbatim}
a <- k * lambda^s
D <- rbind(c(1, -s, s*log(x0/lambda), 0),
           c(0,  0, 1,                0),
           c(0,  0, 0,                1))
J <- t(D) %*% H %*% D
stopifnot(max(abs(J %*% c(s, 1, 0, 0))) < 1e-8)
q_reduced <- (-log1p(-0.5^(1/b))/k)^(1/s)
q_lifted  <- lambda*(-log1p(-0.5^(1/b))/a)^(1/s)
stopifnot(isTRUE(all.equal(q_reduced, q_lifted)))
\end{verbatim}
The matrix \texttt{J} is the pulled-back curvature, which equals the four-coordinate observed information at an exact stationary point of the reduced likelihood (Proposition~\ref{p:fisher}); the program also reports the residual reduced score at the numerical maximum. Minimum full-span probabilities and minimax risks are computed by quadrature and binomial summation. An independent Monte Carlo check with $100{,}000$ replicates for $n=100$, $\rho=0.01$ and $h=1$ gave normalized risk $0.58423$ (standard error $0.00212$), full-span frequency $0.42543$ ($0.00156$) and noncoverage $0.05021$ under the plus alternative; reflection gives the same values under the minus alternative. For the bounded-support example the integrals use the squared difference of square-root densities, which avoids cancellation when the affinity is close to one.


\begin{thebibliography}{99}\small
\setlength{\itemsep}{1pt}

\bibitem[{Basse and Bojinov(2020)}]{basse} Basse, G. and Bojinov, I. (2020). A general theory of identification. \href{https://arxiv.org/abs/2002.06041}{arXiv:2002.06041}.

\bibitem[{Carroll et~al.(2006)}]{carroll} Carroll, R. J., Ruppert, D., Stefanski, L. A. and Crainiceanu, C. M. (2006). \emph{Measurement Error in Nonlinear Models: A Modern Perspective}, 2nd edn. Boca Raton: Chapman \& Hall/CRC.

\bibitem[{Catchpole and Morgan(1997)}]{catchpole} Catchpole, E. A. and Morgan, B. J. T. (1997). Detecting parameter redundancy. \emph{Biometrika} \textbf{84}, 187--196.

\bibitem[{Cole(2020)}]{cole} Cole, D. (2020). \emph{Parameter Redundancy and Identifiability}. Boca Raton: Chapman \& Hall/CRC.

\bibitem[{Cordeiro et~al.(2010)}]{cordeiro2010} Cordeiro, G. M., Ortega, E. M. M. and Nadarajah, S. (2010). The Kumaraswamy Weibull distribution with application to failure data. \emph{Journal of the Franklin Institute} \textbf{347}, 1399--1429. \href{https://doi.org/10.1016/j.jfranklin.2010.06.010}{doi:10.1016/j.jfranklin.2010.06.010}.

\bibitem[{Cordeiro et~al.(2013)}]{cordeiro2013} Cordeiro, G. M., Ortega, E. M. M. and da Cunha, D. C. C. (2013). The exponentiated generalized class of distributions. \emph{Journal of Data Science} \textbf{11}, 1--27.

\bibitem[{Cox(1958)}]{cox} Cox, D. R. (1958). Some problems connected with statistical inference. \emph{Annals of Mathematical Statistics} \textbf{29}, 357--372.

\bibitem[{de Gusmão et~al.(2021)}]{gusmao} de Gusmão, F. R. S., Gomes-Silva, F., de Brito, C. C. R., Silveira, F. V. J., Jale, J. S., Xavier-Júnior, S. F. A. and Marinho, P. R. D. (2021). Analyzing and solving the identifiability problem in the exponentiated generalized Weibull distribution. \emph{Journal of the Egyptian Mathematical Society} \textbf{29}, 21. \href{https://doi.org/10.1186/s42787-021-00130-x}{doi:10.1186/s42787-021-00130-x}.

\bibitem[{Donoho and Liu(1991)}]{donoho} Donoho, D. L. and Liu, R. C. (1991). Geometrizing rates of convergence, II. \emph{Annals of Statistics} \textbf{19}, 633--667.

\bibitem[{Efron(1988)}]{efron} Efron, B. (1988). Logistic regression, survival analysis, and the Kaplan--Meier curve. \emph{Journal of the American Statistical Association} \textbf{83}, 414--425.

\bibitem[{Elgarhy et~al.(2018)}]{elgarhy} Elgarhy, M., ul Haq, M. A. and Ain, Q. (2018). Exponentiated generalized Kumaraswamy distribution with applications. \emph{Annals of Data Science} \textbf{5}, 273--292. \href{https://doi.org/10.1007/s40745-017-0128-x}{doi:10.1007/s40745-017-0128-x}.

\bibitem[{Famoye et~al.(2005)}]{famoye} Famoye, F., Lee, C. and Olumolade, O. (2005). The beta-Weibull distribution. \emph{Journal of Statistical Theory and Applications} \textbf{4}, 121--136.

\bibitem[{Guo et~al.(2011)}]{guo} Guo, D., Wu, Y., Shamai, S. and Verdú, S. (2011). Estimation in Gaussian noise: properties of the minimum mean-square error. \emph{IEEE Transactions on Information Theory} \textbf{57}, 2371--2385.

\bibitem[{Gustafson(2015)}]{gustafson} Gustafson, P. (2015). \emph{Bayesian Inference for Partially Identified Models: Exploring the Limits of Limited Data}. Boca Raton: Chapman \& Hall/CRC.

\bibitem[{Imbens and Manski(2004)}]{imbens} Imbens, G. W. and Manski, C. F. (2004). Confidence intervals for partially identified parameters. \emph{Econometrica} \textbf{72}, 1845--1857.

\bibitem[{Klakattawi(2022)}]{klak} Klakattawi, H. S. (2022). Survival analysis of cancer patients using a new extended Weibull distribution. \emph{PLoS ONE} \textbf{17}, e0264229. \href{https://doi.org/10.1371/journal.pone.0264229}{doi:10.1371/journal.pone.0264229}.

\bibitem[{Le~Cam(1986)}]{lecam} Le Cam, L. (1986). \emph{Asymptotic Methods in Statistical Decision Theory}. New York: Springer.

\bibitem[{Manski(2003)}]{manski} Manski, C. F. (2003). \emph{Partial Identification of Probability Distributions}. New York: Springer.

\bibitem[{Morris et~al.(2019)}]{morris} Morris, T. P., White, I. R. and Crowther, M. J. (2019). Using simulation studies to evaluate statistical methods. \emph{Statistics in Medicine} \textbf{38}, 2074--2102.

\bibitem[{Mudholkar and Srivastava(1993)}]{mudholkar} Mudholkar, G. S. and Srivastava, D. K. (1993). Exponentiated Weibull family for analyzing bathtub failure-rate data. \emph{IEEE Transactions on Reliability} \textbf{42}, 299--302.

\bibitem[{Paulino and Pereira(1994)}]{paulino} Paulino, C. D. M. and Pereira, C. A. B. (1994). On identifiability of parametric statistical models. \emph{Journal of the Italian Statistical Society} \textbf{3}, 125--151. \href{https://doi.org/10.1007/BF02589044}{doi:10.1007/BF02589044}.

\bibitem[{Rothenberg(1971)}]{rothenberg} Rothenberg, T. J. (1971). Identification in parametric models. \emph{Econometrica} \textbf{39}, 577--591.

\bibitem[{Sadinle et~al.(2019)}]{sadinle} Sadinle, M., Lei, J. and Wasserman, L. (2019). Least ambiguous set-valued classifiers with bounded error levels. \emph{Journal of the American Statistical Association} \textbf{114}, 223--234.

\bibitem[{San Martín and Quintana(2002)}]{sanmartin} San Martín, E. and Quintana, F. A. (2002). Consistency and identifiability revisited. \emph{Brazilian Journal of Probability and Statistics} \textbf{16}, 99--106.

\bibitem[{Shahbaz et~al.(2012)}]{shahbaz} Shahbaz, M. Q., Shahbaz, S. and Butt, N. S. (2012). The Kumaraswamy--inverse Weibull distribution. \emph{Pakistan Journal of Statistics and Operation Research} \textbf{8}, 479--489. \href{https://doi.org/10.18187/pjsor.v8i3.520}{doi:10.18187/pjsor.v8i3.520}.

\bibitem[{Stoye(2009)}]{stoye} Stoye, J. (2009). More on confidence intervals for partially identified parameters. \emph{Econometrica} \textbf{77}, 1299--1315.

\bibitem[{Teicher(1963)}]{teicher} Teicher, H. (1963). Identifiability of finite mixtures. \emph{Annals of Mathematical Statistics} \textbf{34}, 1265--1269.

\bibitem[{Tsybakov(2009)}]{tsybakov} Tsybakov, A. B. (2009). \emph{Introduction to Nonparametric Estimation}. New York: Springer.

\bibitem[{van der Vaart(1998)}]{vdv} van der Vaart, A. W. (1998). \emph{Asymptotic Statistics}. Cambridge: Cambridge University Press.

\end{thebibliography}
\end{document}